\documentclass[aps,prb,onecolumn,notitlepage,11pt,superscriptaddress,nofootinbib,longbibliography]{revtex4-2}
\usepackage{amsmath,amssymb,bm}
\usepackage{graphicx}
\usepackage{xcolor}
\usepackage[colorlinks=true,linkcolor=blue,citecolor=blue,urlcolor=blue]{hyperref}

\newcommand{\dgamma}{\Delta\gamma}

\newcommand{\glat}{\gamma_{\rm lat}}

\begin{document}

\title{Electrical generation of phonon angular momentum in a chiral conductor}

\author{Swagata Acharya}
\email{swagata.acharya@nlr.gov}
\affiliation{National Laboratory of the Rockies, Golden, Colorado, USA}
\author{Mark van Schilfgaarde}
\affiliation{National Laboratory of the Rockies, Golden, Colorado, USA}

\begin{abstract}
A temperature gradient was recently shown to produce a mechanical torque in chiral tellurium that reverses with both
heat flow and handedness, and was attributed to phonon angular momentum. Here we show that a d.c. current at uniform
temperature can likewise drive angular momentum into the tellurium lattice. Current favours one direction of phonon travel, and ionic circulation turns this imbalance into an internal torque. Combining
first-principles electronic structure and electron–phonon coupling with machine-learned anharmonic lattice dynamics, we
calculate this torque mode by mode without fitting phonon lifetimes or populations. Two acoustic branches have opposite
preferred directions of travel but the same sense of circulation, so their torques add without phase coherence. At the
wavevector we examine in detail, warming from low to room temperature reduces the angular momentum stored in each acoustic
pair yet nearly doubles the torque it transfers at fixed bias. Detecting the effect calls for local thermometry, because
Peltier heating can mimic both current and handedness reversals.
\end{abstract}
\maketitle

\section{Introduction}

In 1915, Einstein and de Haas showed that reversing the magnetization of a suspended iron cylinder
sets it into torsional oscillation.~\cite{Einstein1915} Barnett demonstrated the converse,
magnetizing a body by rotating it.~\cite{Barnett1915} Both effects revealed that angular momentum
can pass between magnetization and mechanical motion, but not how the individual atoms move during
the exchange. A century later, experiments on ultrafast demagnetization began to answer this
question. Dornes \emph{et al.} observed shear waves launched by the rapid loss of magnetization in
iron,~\cite{Dornes2019} while Tauchert \emph{et al.} showed that angular momentum lost by the spins
in nickel is transferred to polarized lattice vibrations.~\cite{Tauchert2022} A crystal can
therefore absorb angular momentum through internal atomic motion well before the body begins to turn.

The familiar picture of a phonon as a travelling compression obscures this possibility. An ion oscillating along a
straight line sweeps out no area, but two perpendicular displacement components oscillating out of phase can carry it
around an ellipse. The angular momentum of this orbit is twice the ionic mass times the signed area swept out per unit
time. When the contributions of all the ions in a unit cell do not cancel, each quantum of the vibration carries a net
angular momentum. McLellan formulated lattice dynamics in terms of angular momentum states in 1988,~\cite{McLellan1988}
and Zhang and Niu later showed how phonons enter the angular momentum balance of the Einstein--de Haas
effect.~\cite{ZhangNiu2014} The prediction and observation of chiral phonons in two-dimensional
crystals~\cite{ZhangNiu2015,Zhu2018} and the observation of ionic circulation in quartz and
$\alpha$-HgS~\cite{Ueda2023,Ishito2023} then established this physics in nonmagnetic solids. In tellurium, even an
acoustic mode with a large longitudinal displacement can carry angular momentum through its admixture of transverse motion.~\cite{SunTe}

In a nonmagnetic crystal at equilibrium, each travelling wave and its time reverse have equal populations. The ions
traverse the same orbits in opposite senses, so that their angular momenta cancel. A temperature gradient lifts this
cancellation by favouring phonons travelling in one direction, as Hamada \emph{et al.} showed
theoretically~\cite{Hamada2018} and as subsequent calculations illustrate across a wide range of
materials.~\cite{Mao2026Thermal} In tellurium, Zhang \emph{et al.} measured a torque on the supports of a crystal
carrying a steady heat current, which changed sign with either the direction of heat flow or the handedness of the
crystal.~\cite{Miao2025} The contrast with the original Einstein--de Haas experiment is instructive. There, the transfer
of angular momentum to the lattice was transient, accompanying a change in magnetization. In tellurium, a steady heat
flux sustains a mechanical torque while the phonon populations remain stationary.

An electric current also changes the relative occupations of time-reversed states. In 1985 Levitov, Nazarov and
Eliashberg showed that an electric field can induce a magnetization in a conductor of appropriate
symmetry.~\cite{Levitov1985} Edelstein subsequently calculated how a current polarizes the spins of a two-dimensional
electron gas with spin--orbit coupling and broken inversion symmetry.~\cite{Edelstein1990} In tellurium the helical
arrangement of the atoms permits a magnetization along the current, with the sign set by the crystal
handedness.~\cite{Furukawa2017,Tsirkin2018,Sakano2020,Calavalle2022} Current-carrying electrons can also drive the
lattice itself, as illustrated by the amplification of sound by drifting carriers and by current-induced forces in
atomic wires.~\cite{Weinreich1956,Hutson1961,Dundas2009,Bode2011} In a chiral conductor, electron--phonon coupling
should therefore allow a current to generate angular momentum in the ionic motion, the phonon Edelstein effect proposed
by Yokoyama.~\cite{Yoko} A related mechanical torque arising from phonon drag has been estimated within a drift
approximation.~\cite{Peshcherenko2026}  Here we do not assume a drifting phonon distribution but compute the electronic emission and absorption rates and the lattice lifetime of each mode.

The symmetry that permits a longitudinal phonon angular momentum in tellurium also permits chirality-induced spin
selectivity (CISS), in which an initially unpolarized electron beam traversing a chiral molecule emerges spin-polarized
along its direction of travel.~\cite{Gohler2011,Naaman2012,Evers2022} Reflection in a plane containing the transport
axis exchanges the enantiomers, reversing both this spin and the ionic circulation of a wave travelling in a given
direction.~\cite{Nuo} We previously showed that coherent lattice motion in a helix can spin-polarize transmitted
electrons.~\cite{AcharyaUnified2026} Conversely, our calculations for biased tellurium showed that a d.c. current
preferentially populates one of two time-reversed waves, even while both remain damped.~\cite{AcharyaSelection2026}
Reversing the current exchanges the favoured waves, whereas reflecting the crystal at fixed current preserves the
preferred direction of propagation and reverses the ionic circulation.

\begin{figure}[htbp]
\centering\includegraphics[width=\linewidth]{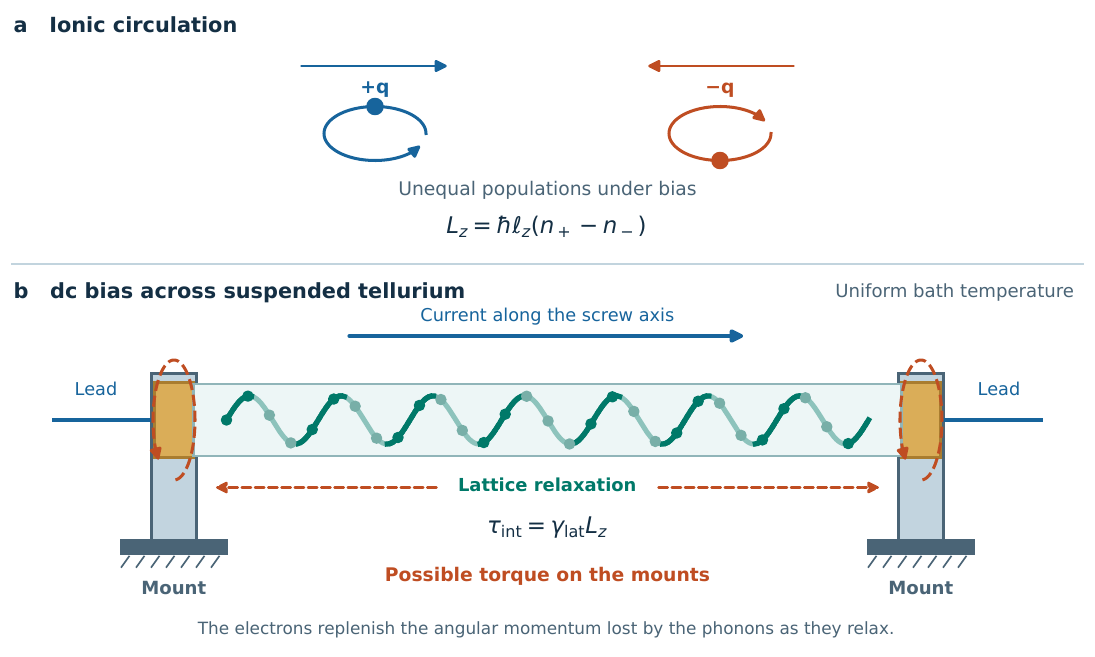}
\caption{\textbf{From a d.c. current to a mechanical torque.} \textbf{a}, Viewed along the screw axis, the ions in time-reversed modes traverse their orbits in opposite senses. Unequal populations give a net angular momentum when the ionic contributions within a cell sum to a finite $\ell_z$. \textbf{b}, A d.c. current maintains this imbalance as anharmonic relaxation transfers angular momentum to the rest of the crystal. Dashed arrows illustrate a possible path to the mounts. The electronic reaction and angular momentum exchanged with the leads determine how much of this internal transfer appears as a mechanical load. The relative signs of the cantilever deflections depend on the mechanical boundary conditions.}
\label{overview}
\end{figure}

Here we connect the phonon Edelstein effect to the Einstein--de Haas effect by calculating the rate at which angular
momentum passes from the electrons, through individual phonon pairs, to the rest of the crystal
(Fig.~\ref{overview}). We call this rate the internal torque. In the steady state, the electrons continually replenish
the angular momentum that a pair loses through anharmonic decay, so that, in a relaxation-time model, the torque is the
product of the pair's excess angular momentum and its lattice relaxation rate. We obtain the electronic emission and
absorption rates from vertex-corrected quasiparticle self-consistent $GW$ bands and frozen-phonon derivatives at the
zone centre, extended approximately to finite wavevector.~\cite{AcharyaSelection2026} A machine-learned interatomic
potential supplies the ionic orbits and phonon decay rates. Together these determine the stationary populations and
signed torque of each pair at a given bias, filling and contact coupling, without fitted phonon lifetimes, populations
or torque scale.

In tellurium, the preferred direction of propagation is
opposite in two acoustic branches, but so is the ionic circulation at a given wavevector. The two branches therefore
transfer angular momentum in the same direction, even when the phonons have random phases. In the acoustic pairs we examine in detail, warming
from low to room temperature reduces the angular momentum stored in each acoustic pair but nearly doubles its rate of transfer at
fixed bias, while the four optical pairs together change the total by only a few percent. Finally, we relate this
internal transfer to the angular momentum balance of the suspended crystal and propose a control measurement to
distinguish the electrical response from torque generated by Peltier heating.

\section{Results}
\subsection*{Angular momentum of the selected phonons in tellurium}

In tellurium we quantify both the direction of travel and the
ionic circulation. We write the mechanical angular momentum per phonon along the screw axis as $\hbar\ell_z$. For a
normalized mass-weighted eigenvector $\bm\epsilon$,
\begin{equation}
 \ell_z(q)=2\sum_a {\rm Im}\,[\epsilon_{ax}^*(q)\epsilon_{ay}(q)],\qquad
 L_z=\hbar\ell_z(q)(n_+-n_-),
 \label{moment}
\end{equation}
where the sum runs over the atoms in a cell, $q>0$ in the expression for $L_z$, and $L_z$ is the excess angular momentum
of the pair. With $\bm\epsilon(-q)=\bm\epsilon(q)^*$, $\ell_z$ is odd in $q$, so equal populations, including the
zero-point contributions, give no net angular momentum.~\cite{ZhangNiu2014} The orbits need not be circular; $\ell_z$ is
finite whenever their signed areas do not cancel within the cell. 

\begin{figure}[tbp]
\centering\includegraphics[width=\linewidth]{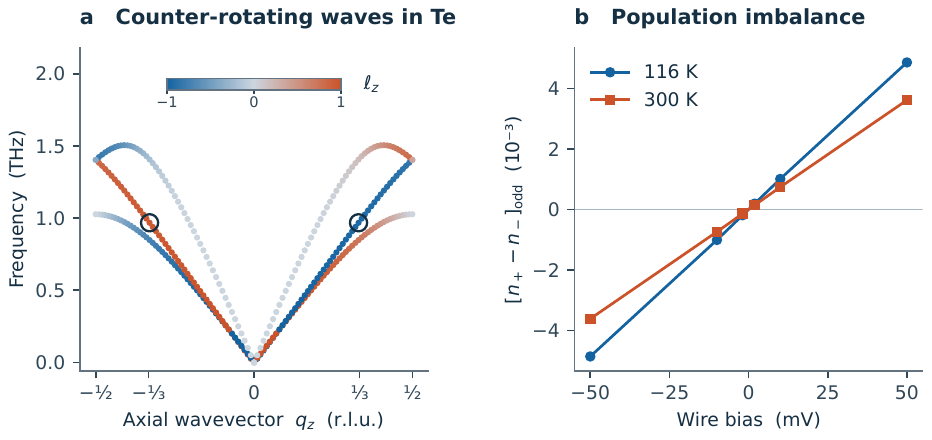}
\caption{\textbf{Opposite circulation and unequal populations in tellurium.} \textbf{a}, Acoustic branches along the screw axis. Colour gives the axial angular momentum in units of $\hbar$. Rings mark the 0.97 THz pair near $q_z=\pm1/3$ in reciprocal lattice units. Negative wavevectors follow by time reversal. \textbf{b}, Bias-odd occupation difference for this pair from the steady rate equation. Points use both polarities at 1.90, 10 and 50 mV. The wire bias is the voltage across 16 cells.}
\label{waves}
\end{figure}

We evaluated 18 time-reversed pairs with wavevectors along the screw axis: four branches at four wavevectors and two
further branches near $q_z=1/3$ (Tables S1 and S2). At this last wavevector, the two acoustic pairs provide a
particularly direct test. A phonon at positive $q$ carries $+0.721\hbar$ at 0.85~THz and $-0.945\hbar$ at 0.97~THz, so
the relative signs of the two population imbalances determine whether their contributions add or cancel. We follow the
0.97~THz pair from electronic transitions to torque because it gives the largest torque of the six pairs at this
wavevector (Figs.~\ref{waves} and \ref{signed}).

A linewidth describes how a small excess population decays, but it does not by itself determine the stationary
population, which also depends on the rate of spontaneous phonon emission. We therefore take both the absorption and
emission coefficients for tellurium from our work on phonon selection,~\cite{AcharyaSelection2026} normalized for
travelling modes on a 16-cell wire (Methods and Supplementary Section S1). If anharmonic scattering relaxes each
population towards the Bose occupation $n_B$ at rate $\glat$, the occupation of each partner $s=\pm$, with $+$ denoting positive $q$, obeys
\begin{equation}
 \dot n_s=\Gamma_{{\rm em},s}-\gamma_s^e n_s-\glat(n_s-n_B),\qquad
 n_s^{\rm st}-n_B=\frac{\Gamma_{{\rm em},s}-n_B\gamma_s^e}{\glat+\gamma_s^e}.
 \label{rate}
\end{equation}
Here $\Gamma_{{\rm em},s}$ is the electronic emission coefficient and $\gamma^e_s=\Gamma_{{\rm abs},s}-\Gamma_{{\rm em},s}$
is the electronic damping, where $\Gamma_{{\rm abs},s}$ is the absorption coefficient. At equilibrium, detailed balance makes
the numerator vanish. At a wire bias of 10~mV, the stationary occupation of the positive-$q$ member of the 0.97~THz pair
exceeds that of its partner by about $10^{-3}$, and reversing the bias favours the negative-$q$ wave. The bias-odd part
of this difference, $H=[n_+-n_-]_{\rm odd}$, is approximately linear at small bias at both 116 and 300~K
[Fig.~\ref{waves}(b)]. It survives a much larger thermal background: at room temperature, where $k_BT$
is six times the phonon energy and each wave holds about six phonons, a bias of 1.90~mV gives $H=1.4\times10^{-4}$. By
Eq.~\eqref{moment}, this imbalance gives the lattice an angular momentum linear in bias, which is the phonon Edelstein response.~\cite{Yoko}

The angular momentum does not require phase coherence, because it depends only on the sense in which the ions traverse
their orbits: the occupations $n_s=\langle b_s^\dagger b_s\rangle$ of the two waves can differ while the mean amplitude
$\langle b_s\rangle$ of each vanishes. The stationary solution of Eq.~\eqref{rate} holds while $\glat+\gamma_s^e>0$. A
change in sign of this sum would mark the onset of gain and of coherent amplification;~\cite{AcharyaSelection2026} both
partners remain damped in the low-bias regime considered here.

\subsection*{Angular momentum transfer at constant occupation}

Anharmonic relaxation continually removes angular momentum from a pair, and in the steady state the electrons supply it at the same rate. Multiplying Eq.~\eqref{rate} by the angular momentum of each partner and summing gives, for the bias-odd transfer to the remaining lattice degrees of freedom,
\begin{equation}
 \tau_{\rm int}=\hbar\ell_z\glat H
 \simeq \hbar\ell_z [\Delta\Gamma_{\rm em}-n_B\dgamma]_{\rm odd},
 \label{pump}
\end{equation}
where $\Delta$ denotes the coefficient at positive $q$ minus that of its partner, and the approximate form holds for
$\glat\gg|\gamma_s^e|$. In this limit, faster relaxation lowers the excess population in nearly the same proportion as
it raises the decay rate, so the transfer is set by the electronic supply. Warming from 116 to 300~K at 10~mV
illustrates the difference between population and transfer. For the 0.97~THz pair, $H$ falls from $1.01\times10^{-3}$ to
$0.74\times10^{-3}$ while $\hbar\glat$ rises from about 93 to 250~$\mu$eV, so the magnitude of the torque, proportional
to their product, nearly doubles. This increase reflects a larger electronic supply, not faster relaxation as such. The
0.85~THz pair behaves similarly (Table S3).

\begin{figure}[tbp]
\centering\includegraphics[width=\linewidth]{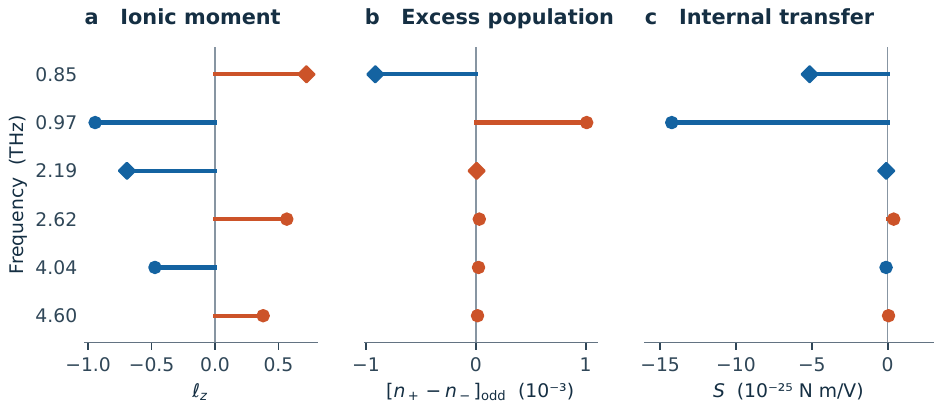}
\caption{\textbf{Two sign reversals make the acoustic contributions add.} Each row follows a time-reversed pair near $q_z=1/3$ at 116 K from \textbf{a}, the ionic moment at positive $q$, through \textbf{b}, the bias-odd excess population at 10 mV, to \textbf{c}, the internal torque per volt $S=\tau_{\rm int}/V$. Orange and blue indicate positive and negative values. Circles mark branches sampled at all four wavevectors. Diamonds mark two additional branches evaluated here. Table S1 gives the small optical contributions.}
\label{signed}
\end{figure}

We find that the two acoustic branches reinforce one another (Fig.~\ref{signed}). At positive bias the current favours the negative-$q$ wave at 0.85 THz and the positive-$q$ wave at 0.97 THz. The preferred direction of travel reverses between the branches, as does the angular momentum at fixed $q$. Both excess populations therefore carry negative angular momentum. Among the four optical pairs, two reinforce the acoustic contribution and two oppose it. The balance of these signed transfers determines the torque. At 10 mV the magnitude of the sum over all six pairs near $q_z=1/3$ approximately doubles on warming from 116 to 300 K (Table S3).

\subsection*{From a phonon pair to a crystal}
\begin{figure}[tbp]
\centering\includegraphics[width=\linewidth]{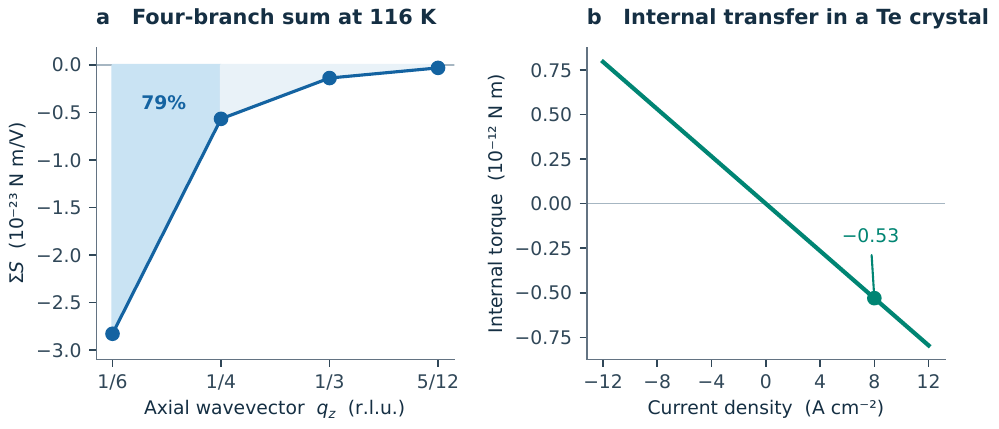}
\caption{\textbf{Sensitivity of the internal torque estimate to wavevector.} \textbf{a}, Signed response of the four branches with a common wavevector grid. The first interval supplies 79\% of the trapezoidal integral. \textbf{b}, Linear extrapolation for a $1\times0.2\times0.1$ mm$^3$ crystal with $\rho=0.2~\Omega$ cm. The point marks $8$ A cm$^{-2}$. The slope assumes independent chains, a 16-cell voltage drop and the restricted integral in \textbf{a}. No mechanical transfer factor is included.}
\label{scale}
\end{figure}

To estimate a scale for an electrical experiment, we follow the four branches for which we have rates at four wavevectors along $\Gamma$--A (Table S2). Their summed transfer per volt changes by almost two orders of magnitude across the interval [Fig.~\ref{scale}(a)]. The ionic moment of the dominant branch changes by less than ten percent. Its occupation imbalance and relaxation account for most of the variation. Even at the single wavevector where six branches are available, including the two additional branches changes the sum from $-1.39$ to $-1.91\times10^{-24}$ N m/V. A sum over the full crystal could contain further reinforcement or cancellation.

We treat the chains as independent and assign the field $E$ a voltage drop $V=EL$ over the calculated length $L=9.48$ nm. For each positive reduced wavevector we count its time reverse once through Eq.~\eqref{moment}. With unit-cell volume $\Omega$ the resulting internal transfer per crystal volume $\mathcal V$ is
\begin{equation}
 \frac{\tau_{\rm int}^{\rm sample}}{\mathcal V}=\kappa E,\qquad
 \kappa=\frac{L}{\Omega}\int_{1/6}^{5/12}\sum_\nu S_\nu(q_z)\,dq_z,\qquad
 S_\nu=\frac{\tau_{{\rm int},\nu}}{V}.
 \label{scaleeq}
\end{equation}
We obtain $\kappa\simeq-1.7\times10^{-4}$ N m m$^{-3}$ per V m$^{-1}$ for the chosen orientation. The narrow interval between $1/6$ and $1/4$ supplies nearly four fifths of this estimate. We therefore use it to set a scale for the experiment, leaving the bulk coefficient open. For the crystal dimensions used by Zhang \emph{et al.},~\cite{Miao2025} a field of 160 V/m gives an internal transfer of about $5.3\times10^{-13}$ N m [Fig.~\ref{scale}(b)]. This is roughly one twentieth of the measured thermal torque of $10^{-11}$ N m, but the two numbers are not directly comparable: ours is the angular momentum transferred inside the crystal, before any mechanical transfer factor, which we do not compute, whereas theirs is the load on the supports. At the illustrative resistivity $0.2~\Omega$ cm, the field corresponds to $8$ A cm$^{-2}$ and a local bias of only $1.52~\mu$V. Extrapolating the electronic response to that bias presumes the linear behaviour persists below our smallest calculated voltage.

\section{Discussion}

The angular momentum transferred within the crystal must be distinguished from the torque that the crystal exerts on its
supports. Equation~\eqref{pump} describes angular momentum leaving a selected phonon pair, which anharmonic decay may
redistribute among other vibrations before any reaches the supports. The electrons experience an opposite reaction, so
this internal exchange cancels in the angular momentum balance of the whole device. In steady state, the torques exerted
by the supports must balance any other external torques together with the net angular momentum flux through the
boundaries, including that carried by the electrical leads. A large internal transfer can therefore coexist with a small
net torque on the supports. Even if the net torque vanishes, the two supports may experience equal and opposite
torques. Predicting the individual deflections requires knowing how the forces are distributed and the mechanical
boundary conditions.

A measurement on the supports must also separate the direct electrical torque from a thermal torque of the same
symmetry. Reflection in a plane containing the screw axis preserves the axial current but reverses the axial angular
momentum, so we expect the electrical torque to change sign between mirror-related devices, as well as under current
reversal. Joule heating, $\rho J^2\mathcal V$ (about 0.26~mW at the point in Fig.~\ref{scale}(b)), is even in current
and can be separated on that basis. The Peltier heat rate at a junction, $(\Pi_1-\Pi_2)I$, however, changes sign with
the current.~\cite{Pelt} By heating one end of the crystal and cooling the other, it creates a gradient along the screw
axis, the geometry in which a thermal torque has been measured in tellurium.~\cite{Miao2025} The resulting torque shares
both reversals with the electrical response and can appear at the fundamental frequency of an alternating current. We
therefore propose calibrating the cantilevers against imposed gradients at zero current, then using local thermometers
and independent heaters to cancel the current-odd temperature profile at fixed current. Thermometry along the crystal is
essential, because equal end temperatures can conceal gradients near the junctions. Varying the contact thermopowers
would provide an independent check.

\section{Conclusion}

We have shown how a d.c. current can sustain angular momentum transfer through the lattice of a nonmagnetic conductor,
even when the vibrations have no common phase. The phase relation between displacements at successive sites allows
electrons to distinguish a wave's direction of travel, while the phase relation between perpendicular displacements
of each ion determines its sense of circulation. In tellurium, the current selects opposite directions of travel in two
acoustic branches but the same sense of circulation. As these phonons relax, passing angular momentum to the rest of the
crystal, the electrons replenish it. Warming makes the difference between storage and transfer particularly clear: on going from low to room temperature at fixed bias, each acoustic pair stores less angular momentum, yet the torque it
transfers nearly doubles in magnitude. Mode-resolved measurements of populations and relaxation rates, combined with the
calculated ionic orbits, could determine this transfer independently of cantilever deflections. Comparison with the
torque measured after cancelling current-induced temperature gradients would then constrain how much reaches the
supports, provided enough of the phonon spectrum is sampled.

\section{Methods}
\subsection*{Electronic rates and phonon normalization}
We evaluate the lowest-order phonon self-energy with lead-populated electronic Green functions. The interaction for each pair has the form $\sum_{s=\pm}(c^\dagger A_s c\, b_s+{\rm h.c.})$. For an absorption vertex $A_s$, the linewidth in energy units is $\hbar\gamma^e_s={\rm Re}\,i(\Pi_s^>-\Pi_s^<)$ and $\hbar\Gamma_{{\rm em},s}={\rm Re}\,i\Pi_s^<$. We use
\begin{equation}
 \Pi_s^{\lessgtr}=-i\int\frac{dE}{2\pi}{\rm Tr}
 [A_s^\dagger G^{\lessgtr}(E) A_s G^{\gtrless}(E-\hbar\omega)] .
\end{equation}
The lesser product takes an occupied state at $E$ to a vacant state at $E-\hbar\omega$ by emission. The same electronic distribution enters both partner calculations. We solve the phonon kinetics without feeding the occupations back into the electronic self-energy. We define $[X]_{\rm odd}=(X(V)-X(-V))/2$ after solving separately at each bias.

For tellurium we use the vertex-corrected quasiparticle self-consistent $GW$ bands with spin--orbit coupling and the 18-orbital Wannier representation of Ref.~\onlinecite{AcharyaSelection2026}.~\cite{vanSchilfgaarde2006,Kotani2007,Cunningham2023,Marzari1997,Mostofi2014} For each of the 18 displaced geometries we relaxed the charge density with the equilibrium self-energy held fixed and constructed the Wannier Hamiltonian in a common gauge.~\cite{AcharyaSelection2026} We use the same reference geometry for the electronic and lattice calculations. We project zone-centre Hamiltonian derivatives onto the finite-wavevector eigenvectors and attach the travelling phase to the displaced atom's cell. This construction approximates the momentum dependence of the deformation potential. For a wave normalized on $N=16$ cells, an atom of mass $M_a$ in cell $j$ contributes the one-phonon displacement~\cite{Gius}
\begin{equation}
 u^{(1)}_{ja\alpha}=\sqrt{\frac{\hbar}{2N M_a\omega}}\,
 \epsilon_{a\alpha}(q_z)e^{2\pi i q_z j}.
 \label{unit}
\end{equation}
We use $\sum_{a\alpha}|\epsilon_{a\alpha}|^2=1$ per cell. Equation~\eqref{unit} converts a deformation potential in eV per \AA{} into a matrix element in eV. Supplementary Section S1 gives the conversion of the stored electronic coefficients before solving Eq.~\eqref{rate}. For the finite segment we sample travelling patterns at the specified phases, with the extended-chain mode count used only in Eq.~\eqref{scaleeq}.

We use $eV=\mu_R-\mu_L$ throughout, with the cell index increasing from left to right. The tellurium wire has end broadenings of 0.3 eV and a retarded energy regulator of 0.1 meV. For each transverse channel we set the reference energy 50 meV below its bulk valence maximum and integrate approximately 1 eV on either side in steps of one phonon energy. We average each electronic coefficient equally over the projection of H and six points on a surrounding ring of radius 0.03 in reduced coordinates before calculating the occupations. The fixed offset compares channels at similar filling. A bulk calculation at a specified carrier density would require a common chemical potential, both valleys and converged transverse weights. The present sampling, energy resolution and approximate finite-$q$ vertex limit the absolute calibration.

\subsection*{Lattice relaxation and crystal estimate}
We calculate third-order force constants with two MACE parameter sets (OMAT PBE and MP PBE refit) using \texttt{janus-core} and \texttt{phono3py}.~\cite{Batatia2022MACE,JanusCore2024,Togo2015,Togo2023} The supercell is $3\times3\times3$, displacement 0.03~\AA, pair cutoff 6~\AA{} and phonon mesh $12\times12\times12$. Twice the half-width in ordinary frequency multiplied by Planck's constant gives $\hbar\glat$. We match branch indices at nominal $q_z=1/6,1/4,1/3,5/12$ to the nearest eigenvectors at 0.17, 0.25, 0.33 and 0.42. Branch labels denote frequencies near $1/3$. Unless stated otherwise, electronic rates, lattice linewidths and occupations are evaluated at 116 K and a wire bias of 10 mV. For the six branches in Fig.~\ref{signed}, the sum of the left- and right-handed $\ell_z$ values at 0.33 is below $4\times10^{-8}$ in magnitude. This checks the ionic sign reversal. The electronic matrix elements have been evaluated for the right-handed structure only; the response of the left-handed crystal follows from reflection in a plane containing the screw axis, which preserves the current and reverses $\ell_z$.

We use the signed 10 mV response at 116 K and trapezoidal integration in reduced coordinates. There are $N_c\,dq_z$ pairs per chain of $N_c$ cells in a positive interval $dq_z$. Dividing by $N_c\Omega$, with $\Omega=17.21\times5.927$~\AA$^3$, gives Eq.~\eqref{scaleeq}. We use $E=\rho J$ with a representative resistivity for $p$-type Te.~\cite{Madelung2004} Assigning the field drop to $L=16\times5.927$~\AA{} is a transport assumption. The scattering calculation uses reservoir occupations and does not determine a bulk mean free path. The independent-chain count omits transverse phonon dispersion. Neither the sign nor the magnitude of the omitted contributions is constrained by this estimate.
\begin{acknowledgments}
This work was authored by the National Laboratory of the Rockies for the U.S.
Department of Energy (DOE) under Contract No.\ DE-AC36-08GO28308.  Funding was
provided by the Computational and Theoretical Chemistry program within the Office
of Basic Energy Sciences, U.S.\ Department of Energy.  SA acknowledges the use of
the National Energy Research Scientific Computing Center, under Contract No.\
DE-AC02-05CH11231 using NERSC award BES-ERCAP0021783.  SA acknowledges the use of
computational resources sponsored by the Department of Energy's Office of Critical
Minerals and Energy Innovation, and located at the National Laboratory of the
Rockies.  The views expressed in the article do not necessarily represent the
views of the DOE or the U.S. Government.  The U.S. Government retains and the
publisher, by accepting the article for publication, acknowledges that the U.S.
Government retains a nonexclusive, paid-up, irrevocable, worldwide license to
publish or reproduce the published form of this work, or allow others to do so,
for U.S. Government purposes.

During the preparation of this manuscript, the authors used Anthropic's Fable 5.1
and Claude Sonnet 5.5 to assist with debugging the electronic-rate and
rate-equation codes, editing the text, typesetting the manuscript in \LaTeX{}, and
plotting the figures. The authors conceived the study and carried out all
mathematical derivations. The authors reviewed and edited all AI-generated output
and take full responsibility for the content of this publication.
\end{acknowledgments}

\linespread{1.11}\selectfont
\bibliography{references_edh}

@article{ZhangNiu2014,
  author  = {L. Zhang and Q. Niu},
  title   = {Angular Momentum of Phonons and the {E}instein--de {H}aas Effect},
  journal = {Phys. Rev. Lett.},
  volume  = {112},
  pages   = {085503},
  year    = {2014},
  doi     = {10.1103/PhysRevLett.112.085503}
}

@article{ZhangNiu2015,
  author  = {L. Zhang and Q. Niu},
  title   = {Chiral Phonons at High-Symmetry Points in Monolayer Hexagonal Lattices},
  journal = {Phys. Rev. Lett.},
  volume  = {115},
  pages   = {115502},
  year    = {2015},
  doi     = {10.1103/PhysRevLett.115.115502}
}

@article{Hamada2018,
  author  = {M. Hamada and E. Minamitani and M. Hirayama and S. Murakami},
  title   = {Phonon Angular Momentum Induced by the Temperature Gradient},
  journal = {Phys. Rev. Lett.},
  volume  = {121},
  pages   = {175301},
  year    = {2018},
  doi     = {10.1103/PhysRevLett.121.175301}
}

@article{Miao2025,
  author  = {H. Zhang and N. Peshcherenko and F. Yang and T. Z. Ward and P. Raghuvanshi and L. Lindsay and C. Felser and Y. Zhang and J.-Q. Yan and H. Miao},
  title   = {Measurement of Phonon Angular Momentum},
  journal = {Nat. Phys.},
  volume  = {21},
  pages   = {1387},
  year    = {2025},
  doi     = {10.1038/s41567-025-02952-3}
}

@article{Zhu2018,
  author  = {H. Zhu and J. Yi and M.-Y. Li and J. Xiao and L. Zhang and C.-W. Yang and R. A. Kaindl and L.-J. Li and Y. Wang and X. Zhang},
  title   = {Observation of Chiral Phonons},
  journal = {Science},
  volume  = {359},
  pages   = {579},
  year    = {2018},
  doi     = {10.1126/science.aar2711}
}

@article{Ishito2023,
  author  = {K. Ishito and H. Mao and Y. Kousaka and Y. Togawa and S. Iwasaki and T. Takenobu and et al.},
  title   = {Truly Chiral Phonons in $\alpha$-{HgS}},
  journal = {Nat. Phys.},
  volume  = {19},
  pages   = {35},
  year    = {2023},
  doi     = {10.1038/s41567-022-01790-x}
}

@misc{AcharyaSelection2026,author={S. Acharya and J. Jackson and M. van Schilfgaarde},title={Current selects the helicity of a chiral phonon},archivePrefix={arXiv},eprint={2610.05714},year={2026}}

@article{Yoko,author={T. Yokoyama},title={Phonon {Edelstein} effect in chiral metals},journal={Phys. Rev. B},volume={112},pages={L020406},year={2025},doi={10.1103/lsv4-z14s}}

@article{Nuo,author={H. Nuomin and F.-F. Song and P. Zhang and D. Sun and D. N. Beratan},title={The properties of current induced chiral phonons recapitulate the characteristics of the {CISS} effect},journal={J. Phys. Chem. Lett.},volume={17},pages={5191--5196},year={2026},doi={10.1021/acs.jpclett.6c00793}}

@article{SunTe,author={Q. Sun and S. Hou and A. H. Said and Y. Pei and J. Ma and W. Tian and C. Li},title={Momentum-resolved direct observation of chiral phonons in elemental tellurium},journal={Phys. Rev. Lett.},volume={136},pages={246101},year={2026},doi={10.1103/5cks-j4ht}}

@article{Pelt,author={I. J. Vera-Marun and J. J. van den Berg and F. K. Dejene and B. J. van Wees},title={Direct electronic measurement of {Peltier} cooling and heating in graphene},journal={Nat. Commun.},volume={7},pages={11525},year={2016},doi={10.1038/ncomms11525}}

@article{Gius,author={F. Giustino},title={Electron-phonon interactions from first principles},journal={Rev. Mod. Phys.},volume={89},pages={015003},year={2017},doi={10.1103/RevModPhys.89.015003}}

@article{Sakano2020,
  author  = {M. Sakano and M. Hirayama and T. Takahashi and S. Akebi and M. Nakayama and K. Kuroda and K. Taguchi and T. Yoshikawa and K. Miyamoto and T. Okuda and K. Ono and H. Kumigashira and T. Ideue and Y. Iwasa and N. Mitsuishi and K. Ishizaka and S. Shin and T. Miyake and S. Murakami and T. Sasagawa and T. Kondo},
  title   = {Radial Spin Texture in Elemental Tellurium with Chiral Crystal Structure},
  journal = {Phys. Rev. Lett.},
  volume  = {124},
  pages   = {136404},
  year    = {2020},
  doi     = {10.1103/PhysRevLett.124.136404}
}

@article{Furukawa2017,
  author  = {T. Furukawa and Y. Shimokawa and K. Kobayashi and T. Itou},
  title   = {Observation of Current-Induced Bulk Magnetization in Elemental Tellurium},
  journal = {Nat. Commun.},
  volume  = {8},
  pages   = {954},
  year    = {2017},
  doi     = {10.1038/s41467-017-01093-3}
}

@article{Calavalle2022,
  author  = {F. Calavalle and M. Su\'{a}rez-Rodr\'{i}guez and B. Mart\'{i}n-Garc\'{i}a and A. Johansson and D. C. Vaz and H. Yang and I. V. Maznichenko and S. Ostanin and A. Mateo-Alonso and A. Chuvilin and I. Mertig and M. Gobbi and F. Casanova and L. E. Hueso},
  title   = {Gate-Tuneable and Chirality-Dependent Charge-to-Spin Conversion in Tellurium Nanowires},
  journal = {Nat. Mater.},
  volume  = {21},
  pages   = {526},
  year    = {2022},
  doi     = {10.1038/s41563-022-01211-7}
}

@book{Madelung2004,
  author    = {O. Madelung},
  title     = {Semiconductors: Data Handbook},
  edition   = {3},
  publisher = {Springer},
  address   = {Berlin},
  year      = {2004}
}

@article{vanSchilfgaarde2006,
  author  = {M. van Schilfgaarde and T. Kotani and S. Faleev},
  title   = {Quasiparticle Self-Consistent {$GW$} Theory},
  journal = {Phys. Rev. Lett.},
  volume  = {96},
  pages   = {226402},
  year    = {2006},
  doi     = {10.1103/PhysRevLett.96.226402}
}

@article{Kotani2007,
  author  = {T. Kotani and M. van Schilfgaarde and S. V. Faleev},
  title   = {Quasiparticle Self-Consistent {$GW$} Method: A Basis for the Independent-Particle Approximation},
  journal = {Phys. Rev. B},
  volume  = {76},
  pages   = {165106},
  year    = {2007},
  doi     = {10.1103/PhysRevB.76.165106}
}

@article{Cunningham2023,
  author  = {B. Cunningham and M. Gr\"{u}ning and D. Pashov and M. van Schilfgaarde},
  title   = {{QS$G\hat{W}$: Quasiparticle Self-Consistent $GW$ with Ladder Diagrams in $W$}},
  journal = {Phys. Rev. B},
  volume  = {108},
  pages   = {165104},
  year    = {2023},
  doi     = {10.1103/PhysRevB.108.165104}
}

@article{Marzari1997,
  author  = {N. Marzari and D. Vanderbilt},
  title   = {Maximally Localized Generalized {W}annier Functions for Composite Energy Bands},
  journal = {Phys. Rev. B},
  volume  = {56},
  pages   = {12847},
  year    = {1997},
  doi     = {10.1103/PhysRevB.56.12847}
}

@article{Mostofi2014,
  author  = {A. A. Mostofi and J. R. Yates and G. Pizzi and Y.-S. Lee and I. Souza and D. Vanderbilt and N. Marzari},
  title   = {An Updated Version of \texttt{wannier90}: A Tool for Obtaining Maximally-Localised {W}annier Functions},
  journal = {Comput. Phys. Commun.},
  volume  = {185},
  pages   = {2309},
  year    = {2014},
  doi     = {10.1016/j.cpc.2014.05.003}
}

@article{Togo2015,
  author  = {A. Togo and L. Chaput and I. Tanaka},
  title   = {Distributions of Phonon Lifetimes in {B}rillouin Zones},
  journal = {Phys. Rev. B},
  volume  = {91},
  pages   = {094306},
  year    = {2015},
  doi     = {10.1103/PhysRevB.91.094306}
}

@article{Batatia2022MACE,
  author  = {I. Batatia and D. P. Kov\'{a}cs and G. N. C. Simm and C. Ortner and G. Cs\'{a}nyi},
  title   = {{MACE}: Higher Order Equivariant Message Passing Neural Networks for Fast and Accurate Force Fields},
  journal = {Advances in Neural Information Processing Systems},
  volume  = {35},
  pages   = {11423},
  year    = {2022}
}

@article{Togo2023,
  author  = {A. Togo and L. Chaput and T. Tadano and I. Tanaka},
  title   = {Implementation strategies in phonopy and phono3py},
  journal = {J. Phys.: Condens. Matter},
  volume  = {35},
  pages   = {353001},
  year    = {2023},
  doi     = {10.1088/1361-648X/acd831}
}

@misc{JanusCore2024,author={{STFC}},year={n.d.},title={{janus-core}},howpublished={\url{https://github.com/stfc/janus-core}}}

@article{Einstein1915,
  author  = {A. Einstein and W. J. de Haas},
  title   = {Experimental proof of the existence of {A}mp\`{e}re's molecular currents},
  journal = {Proc. K. Ned. Akad. Wet.},
  volume  = {18},
  pages   = {696},
  year    = {1915}
}

@article{Barnett1915,
  author  = {S. J. Barnett},
  title   = {Magnetization by Rotation},
  journal = {Phys. Rev.},
  volume  = {6},
  pages   = {239},
  year    = {1915},
  doi     = {10.1103/PhysRev.6.239}
}

@article{Dornes2019,
  author  = {C. Dornes and Y. Acremann and M. Savoini and others},
  title   = {The ultrafast {E}instein--de {H}aas effect},
  journal = {Nature},
  volume  = {565},
  pages   = {209},
  year    = {2019},
  doi     = {10.1038/s41586-018-0822-7}
}

@article{Tauchert2022,
  author  = {S. R. Tauchert and M. Volkov and D. Ehberger and others},
  title   = {Polarized phonons carry angular momentum in ultrafast demagnetization},
  journal = {Nature},
  volume  = {602},
  pages   = {73},
  year    = {2022},
  doi     = {10.1038/s41586-021-04306-4}
}

@article{Ueda2023,
  author  = {H. Ueda and M. Garc\'{\i}a-Fern\'andez and S. Agrestini and others},
  title   = {Chiral phonons in quartz probed by {X}-rays},
  journal = {Nature},
  volume  = {618},
  pages   = {946},
  year    = {2023},
  doi     = {10.1038/s41586-023-06016-5}
}

@article{Weinreich1956,
  author  = {G. Weinreich},
  title   = {Acoustodynamic Effects in Semiconductors},
  journal = {Phys. Rev.},
  volume  = {104},
  pages   = {321},
  year    = {1956},
  doi     = {10.1103/PhysRev.104.321}
}

@article{Hutson1961,
  author  = {A. R. Hutson and J. H. McFee and D. L. White},
  title   = {Ultrasonic Amplification in {CdS}},
  journal = {Phys. Rev. Lett.},
  volume  = {7},
  pages   = {237},
  year    = {1961},
  doi     = {10.1103/PhysRevLett.7.237}
}

@article{Dundas2009,
  author  = {D. Dundas and E. J. McEniry and T. N. Todorov},
  title   = {Current-driven atomic waterwheels},
  journal = {Nat. Nanotechnol.},
  volume  = {4},
  pages   = {99},
  year    = {2009},
  doi     = {10.1038/nnano.2008.411}
}

@article{Bode2011,
  author  = {N. Bode and S. V. Kusminskiy and R. Egger and F. von Oppen},
  title   = {Scattering Theory of Current-Induced Forces in Mesoscopic Systems},
  journal = {Phys. Rev. Lett.},
  volume  = {107},
  pages   = {036804},
  year    = {2011},
  doi     = {10.1103/PhysRevLett.107.036804}
}

@article{Tsirkin2018,
  author  = {S. S. Tsirkin and P. A. Puente and I. Souza},
  title   = {Gyrotropic effects in trigonal tellurium studied from first principles},
  journal = {Phys. Rev. B},
  volume  = {97},
  pages   = {035158},
  year    = {2018},
  doi     = {10.1103/PhysRevB.97.035158}
}

@article{Edelstein1990,
  author  = {V. M. Edelstein},
  title   = {Spin polarization of conduction electrons induced by electric current in two-dimensional asymmetric electron systems},
  journal = {Solid State Commun.},
  volume  = {73},
  pages   = {233},
  year    = {1990},
  doi     = {10.1016/0038-1098(90)90963-C}
}

@article{Naaman2012,
  author  = {R. Naaman and D. H. Waldeck},
  title   = {Chiral-Induced Spin Selectivity Effect},
  journal = {J. Phys. Chem. Lett.},
  volume  = {3},
  pages   = {2178},
  year    = {2012},
  doi     = {10.1021/jz300793y}
}

@article{Gohler2011,
  author  = {B. G\"{o}hler and V. Hamelbeck and T. Z. Markus and others},
  title   = {Spin Selectivity in Electron Transmission Through Self-Assembled Monolayers of Double-Stranded {DNA}},
  journal = {Science},
  volume  = {331},
  pages   = {894},
  year    = {2011},
  doi     = {10.1126/science.1199339}
}

@article{Evers2022,
  author  = {F. Evers and A. Aharony and N. Bar-Gill and others},
  title   = {Theory of Chirality Induced Spin Selectivity: Progress and Challenges},
  journal = {Adv. Mater.},
  volume  = {34},
  pages   = {2106629},
  year    = {2022},
  doi     = {10.1002/adma.202106629}
}

@misc{AcharyaUnified2026,
  author={S. Acharya and M. van Schilfgaarde},
  title={Chirality-induced spin selectivity as a nonequilibrium effect: a unified test of competing mechanisms},
  archivePrefix={arXiv}, eprint={2610.05710}, year={2026}
}

@article{McLellan1988,
  author={A. G. McLellan},
  title={Angular momentum states for phonons and a rotationally invariant development of lattice dynamics},
  journal={J. Phys. C: Solid State Phys.},volume={21},pages={1177},year={1988},doi={10.1088/0022-3719/21/7/009}
}

@article{Levitov1985,
  author={L. S. Levitov and Yu. V. Nazarov and G. M. Eliashberg},
  title={Magnetoelectric effects in conductors with mirror isomer symmetry},
  journal={Sov. Phys. JETP},volume={61},pages={133},year={1985},
  url={https://www.jetp.ras.ru/cgi-bin/dn/e_061_01_0133.pdf}
}

@article{Peshcherenko2026,
 author={N. Peshcherenko and N. Mao and C. Felser and Y. Zhang},
 title={Direct torque detection of crystal chirality},
 journal={Phys. Rev. B},volume={114},pages={L260102},year={2026},
 doi={10.1103/l6wn-kvbh},archivePrefix={arXiv},eprint={2602.09556}
}

@misc{Mao2026Thermal,
 author={Y. Mao and J. Yang and Y. Yang and T. Deng and Y. Xu},
 title={Mapping the phonon {Edelstein} and magnetization effects across chiral phonon materials},
 archivePrefix={arXiv},eprint={2612.27422},year={2026}
}

\end{document}